\documentclass[sigconf, nonacm]{acmart}

\setcopyright{none}
\renewcommand{\footnotetextcopyrightpermission}[1]{}

\usepackage{subcaption}
\usepackage{enumitem}
\usepackage{booktabs}
\usepackage{multirow}
\usepackage{graphicx}
\usepackage{tabularx}
\usepackage{soul}
\usepackage{listings}
\usepackage{xcolor}

\usepackage[normalem]{ulem}
\usepackage{hyperref}

\hypersetup{
    colorlinks=true,
    urlcolor=blue,
    linkcolor=black,
    citecolor=black
}
\let\oldhref\href
\renewcommand{\href}[2]{\oldhref{#1}{\textcolor{blue}{\uline{#2}}}}

\usepackage{tikz}

\newcommand{\step}[1]{\tikz[baseline={([yshift=-0.6ex]s.center)}]\node[circle,fill=black,
    text=white,inner sep=0pt,minimum size=1.15em,font=\scriptsize\bfseries\sffamily](s){#1};}

\newcommand{\textsb}[1]{{\fontseries{sb}\selectfont #1}}

\begin{document}

\title{Modeling the Classical Side of Fault Tolerance: Compilation and Cycle-Level Simulation for FTQC}

\author{Alexander Knapen}
\authornote{Corresponding author: aknapen@umich.edu}
\affiliation{%
  \institution{University of Michigan}
  \city{Ann Arbor}
  \state{Michigan}
  \country{USA}
}

\author{Yuewen Hou}
\affiliation{%
  \institution{University of Michigan}
  \city{Ann Arbor}
  \state{Michigan}
  \country{USA}
}

\author{Michael J. Keiser}
\affiliation{%
  \institution{Sygaldry Technologies, Inc.}
  \city{Ann Arbor}
  \state{Michigan}
  \country{USA}
}

\author{Chad Rigetti}
\affiliation{%
  \institution{Sygaldry Technologies, Inc.}
  \city{Ann Arbor}
  \state{Michigan}
  \country{USA}
}

\author{Gokul Subramanian Ravi}
\affiliation{%
  \institution{University of Michigan}
  \city{Ann Arbor}
  \state{Michigan}
  \country{USA}
}

\renewcommand{\shortauthors}{Alexander Knapen, Yuewen Hou, Michael J. Keiser, Chad Rigetti, Gokul Subramanian Ravi}
\renewcommand{\acmConference}{}
\definecolor{darkgreen}{rgb}{0.0, 0.5, 0.0}

\begin{abstract}
Fault-tolerant quantum computing (FTQC) requires fine-grained interaction between a classical host CPU and quantum controller to orchestrate real-time execution of complex programs over hundreds of thousands of qubits. In this regime, compiler and resource estimation tools have proven critical for uncovering optimization opportunities and quantifying program execution costs.

However, prior compilation works mainly focus on quantum circuit optimization and scheduling, while it is unclear how best to lower these circuits into an FTQC-tailored instruction set used by the classical host to drive execution on the quantum controller. Similarly, quantum resource estimation hinges on broad assumptions about logical cycle times without modeling the classical compute requirements needed to meet these cycle times.

To address these gaps, we introduce an open-source, end-to-end framework\footnote{Github repo: \url{https://github.com/aknapen/qcast/tree/main}. \href{https://timeline-demos.github.io/timeline-demos/}{Simulation demos here.}} for compiling and simulating the execution of FTQC programs. Our framework takes as input physical circuits describing fault-tolerant logical primitives and uses an LLVM-based compiler to lower them into executable RISC-V assembly with vector quantum instructions that directly encode the SIMD structure of FTQC primitives into the ISA. Through several optimization passes, our compiler reduces program size up to 41$\times$ relative to a scalar ISA encoding. Our simulator extends gem5's RISC-V CPU model and adds a parameterized quantum controller model to simulate execution of the new quantum instructions and fine-grained host-controller interactions cycle by cycle. We perform extensive design space explorations (DSEs) over $>$30,000 simulation configurations, reducing our vector architecture's execution time up to 5.47$\times$ by iteratively fine-tuning design parameters. Moreover, the vector architecture speeds up execution by up to 128$\times$ relative to a DSE-optimized scalar baseline. Overall, our framework enables low-cost DSE and compiler-architecture co-design, while our simulation results strongly position vectorization as a powerful technique for enabling scalable FTQC execution.
\end{abstract}

\maketitle

\section{Introduction}
\begin{figure}
    \centering
    \includegraphics[width=\columnwidth]{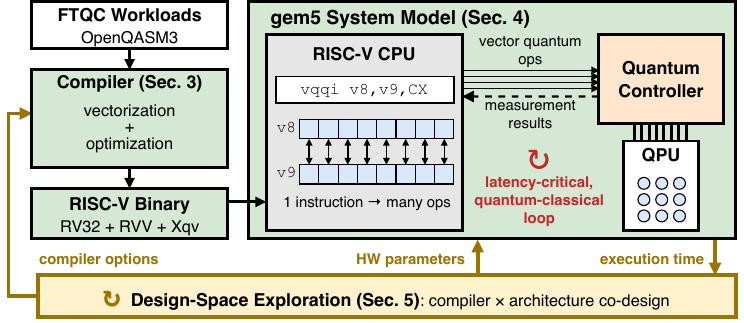}
    \vspace{-0.5cm}
    \caption{Q-CAST's proposed workflow for end-to-end simulation of FTQC workloads. Its compiler targets a vector quantum instruction set built on RISC-V. Its cycle-level architectural simulator includes models for classical host CPU and quantum controller hardware, enabling flexible design space explorations and cross-layer co-design.}
    \label{fig:intro}
    \Description{}
    \vspace{-0.5cm}
\end{figure}

Realizing practical quantum advantage will require fault-tolerant quantum computing (FTQC) systems comprised of hundreds of thousands of qubits in hardware \cite{beverland2022assessing}. Beyond these large quantum resources, performing real-time control and quantum error correction incurs substantial classical computing costs and necessitates fine-grained interactions between the classical and quantum subsystems in a tight feedback loop (Fig. \ref{fig:intro}). As the development of FTQC systems continues to gather pace, sophisticated resource estimation and modeling tools are needed to understand both the classical and quantum cost requirements for executing applications on these systems \cite{osti_3022533}.

Extensive studies have been performed on the quantum resource estimation costs for executing large-scale FTQC programs \cite{webster2026pinnacle, cain2026shor, gidney2021factor, gidney2025factor, tripier2026fault, yoder2025tour, pappalardo2026shors}. However, these resource estimators typically rely on optimistic assumptions that fix QEC cycle times independent of system size, ignoring the classical costs required to meet those assumptions. While limited recent work has begun to examine classical resources costs in FTQC \cite{campsEvaluationClassicalHardware2024, khalid2025impacts, filippov2026architecting}, including their influence on quantum resource costs \cite{khalid2025impacts}, these are mostly restricted to decoding (ignoring qubit control) or rely on highly customized and under-specified in-house toolchains \cite{filippov2026architecting}. Existing open-source classical architectural simulators \cite{binkert2011gem5, carlson2011sniper, austin2002simplescalar, bakhoda2009analyzing, kim2015ramulator, sanchez2013zsim, karandikar2018firesim} can model complex systems with cycle-level accuracy, but they lack understanding of quantum instruction semantics and models of control electronics. In total, then, current resource estimation tools are insufficient for comprehensively modeling classical resource costs in FTQC systems.

One challenge in developing such tools is the need to lower the representation of FTQC programs from abstract quantum circuits into a compiled, assembly-level instruction set architecture (ISA) executable by the underlying control hardware. Quantum compilers themselves are an extensive field of study \cite{litinski2019game, cho2026accelerating, bharadwaj2026c, sethi2025rescq, yoder2025tour, tan2024sat, molavi2025dependency, watkins2024high}, but focus mainly on logical- \cite{litinski2019game, cho2026accelerating, bharadwaj2026c, sethi2025rescq, yoder2025tour, tan2024sat, molavi2025dependency, watkins2024high} and physical-level \cite{qiskit, younis2021berkeley, campbell2023superstaq, suau2026tqec} circuit optimization and transpilation, not on lowering circuits into a hardware-executable ISA. The few works that do explore this \cite{ittah2022qiro, mccaskey2021mlir, filippov2026architecting} either lack explicit assembly-level outputs, are closed-source and preclude extensibility, or do not leverage single-instruction, multiple data (SIMD) optimization opportunities within FTQC logical primitives \cite{tan2024sat}.

Beyond compilation methods, the selected ISA significantly impacts many layers of the compute stack, so its design is a critical performance consideration. For example, the ISA must be capable of expressing both classical instructions for program flow control and readout data movement as well as quantum instructions for directing qubit control and readout. Past works have taken a variety of approaches to quantum-classical ISA design \cite{zhangClassicalArchitectureDigital2023, zhaoDistributedHISQDistributedQuantum2025, butkoUnderstandingQuantumControl2020a, fuEQASMExecutableQuantum2019, guoHiSEPQHighlyScalable2023, taoQtenonLowLatencyArchitecture2025}, but they are often too application- or architecture-tailored and require highly specialized compiler toolchains, both of which fragment the compute stack from compilation down to architecture.

Clearly, a comprehensive, flexible toolchain is required to understand and optimize the classical costs needed for FTQC execution. In this paper, we present \textit{Q-CAST} (Fig. \ref{fig:intro}), a \textbf{Q}uantum \textbf{C}ompilation and \textbf{A}rchitectural \textbf{S}imulation \textbf{T}oolchain for FTQC programs. Q-CAST's compiler takes as input physical quantum circuits describing FTQC logical primitives and lowers them into a quantum+classical assembly ISA. Its architectural simulator then consumes this compiled output, using a set of architectural parameters to simulate execution at the per-clock-cycle granularity. Across ISA, compiler, and architecture design, we exploit SIMD structure in FTQC logical primitives: the ISA exposes vector quantum instructions that directly embed parallel execution within the instruction stream while lowering instruction footprint, the compiler's optimization passes identify same-type operations over sets of independent qubits to lower into these vector instructions, and the architecture augments a classical CPU core model with a quantum-specific datapath that models executing these vector instructions.

Importantly, to reduce fragmentation of different layers of the compute stack, Q-CAST emphasizes compatibility with universally established, open-source compute toolchains. Our quantum instructions extend the RISC-V ISA \cite{waterman2014risc}, our compiler is built as a plugin pass and lightweight backend to the LLVM compiler \cite{lattner2004llvm}, and our simulator is a systematic extension of the gem5 architectural simulator \cite{binkert2011gem5}. To summarize, our main contributions are:
\begin{enumerate}[leftmargin=*]
    \item \textbf{FTQC-Tailored ISA \& Compiler}: we extend the LLVM compiler with multiple optimization and lowering passes and target a vector quantum ISA that exploits abundant SIMD parallelism in FTQC program structure to reduce program size up to 41$\times$ compared to its equivalent scalar compilation. In turn, smaller vector programs reduce our compiler's overall runtime up to 12.4$\times$ when excluding an inefficient, external library for initial circuit parsing.
    \item \textbf{Parameterized Architecture Simulator}: we augment gem5's RISC-V CPU model with a quantum datapath, add a parameterizable model for control and readout electronics, and interface the two to form a tight quantum-classical loop. We further extend gem5 with classical and quantum instruction traces used to build detailed program timelines, aiding system architects with isolating key software and hardware bottlenecks. Lightweight implementation enables $>$30,000 simulated configurations in this work alone.
    \item \textbf{Large-Scale Design Space Exploration}: using Q-CAST's end-to-end toolchain, we perform extensive design space explorations (DSEs) across a benchmark suite of logical primitives. Our benchmark-specific DSEs uncover critical compiler-architecture co-design opportunities and reduce vector architecture runtime up to 5.47$\times$. Overall, our proposed vector architecture achieves up to 128$\times$ speedup compared with its scalar equivalent.
\end{enumerate}
\section{Background \& Related Work}

\subsection{Fault-Tolerant Quantum Computing} \label{sec:bg-ftqc}
Quantum error correction (QEC) bridges the gap in error rates between physical hardware ($10^{-3}$ \cite{acharya2024quantum}) and application requirements for FTQC systems ($10^{-15}$ \cite{beverland2022assessing}) by redundantly encoding multiple faulty physical qubits into a low-error logical qubit. Prominent examples, such as surface \cite{dennis2002topological,fowler2012surface}, color \cite{Bombin_2006}, and bivariate bicycle (BB) codes \cite{bravyi2024high}, trade off physical qubit overhead for error suppression by varying the code's \textit{distance}, $d$, the minimum number of physical faults needed to cause a logical error.

\begin{figure}[ht]
    \centering
    \includegraphics[width=\columnwidth]{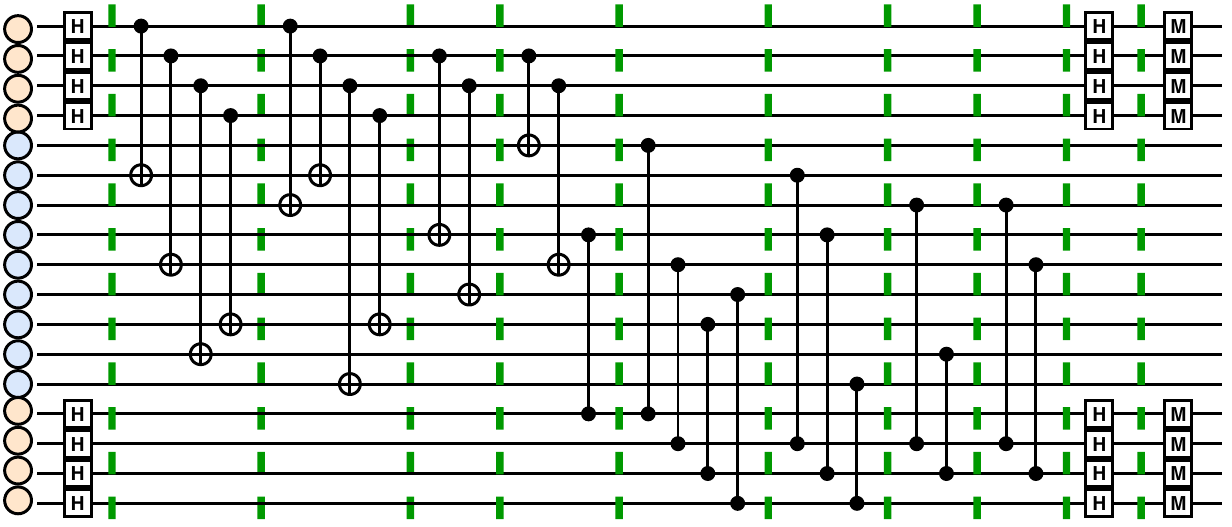}
    \vspace{-0.25cm}
    \caption{SM circuit for a $d=3$ surface code. Data (ancilla) qubits are shown in blue (orange). Each group of gates between vertical green lines can be executed in parallel.}
    \label{fig:sm-circuit}
    \vspace{-0.3cm}
\end{figure}

In this formalism, FTQC programs execute sequences of logical gates, each of which is decomposed into a collection of physical gates either transversally (physical gates across all data qubits), via lattice or code surgery \cite{horsman2012surface, cowtan2024css}, or through magic state consumption (e.g., cultivation \cite{gidney2024magic}). Logical gate sequences are interleaved with $d$ rounds of stabilizer measurement (SM) circuits (Fig.~\ref{fig:sm-circuit}) to combat errors and preserve fault tolerance. In each round, ancilla qubits measure parity checks on data qubits encoding the logical state, and XORs between consecutive measurements of the same ancillas produce classical error syndromes. A real-time classical decoder processes these syndromes to predict the logical effect of errors and a host CPU tracks these effects via Pauli frame updates \cite{knill2005quantum} or by directing control electronics to apply corrective gates, forming tight quantum-classical feedback loops (Fig. \ref{fig:intro}) that can require microsecond-scale latency to avoid exponential slowdowns \cite{terhal2015quantum}.

Decomposing logical operations and repeating SM circuits incur substantial physical gate overheads which stress the classical resources in this feedback loop. Prior work has proposed defining the SM circuit as a macro-op and storing its physical instructions within microcode engines in hardware \cite{tannu2017taming}, but large instruction overheads from logical operations remain. Fortunately, both decompositions exhibit highly repetitive structures in which identical physical gates target multiple qubits simultaneously \cite{tan2024sat}. This execution pattern mirrors classical \textit{single instruction, multiple data (SIMD)} parallelism \cite{flynn1966very}, where vector instruction sets \cite{IntelAVX512, riscvvspec10} and microarchitectures have been used to condense program size and parallelize execution. This motivates an alternative approach to mitigate FTQC instruction overheads directly within the ISA itself.

\subsection{Compilation} \label{sec:bg-compilation}
A sophisticated compiler toolchain consisting of many abstraction layers is needed to translate an FTQC logical circuit into instructions executable by a control system. Logical transpilation first optimizes the logical circuit into a more resource-efficient form (layer 1), it is then decomposed into a much larger sequence of physical gates interleaved with SM rounds according to the QEC code (layer 2), the physical circuit representation is lowered into an assembly-level quantum-classical instruction set executable by hardware (layer 3), and these instructions are synthesized by control electronics into modality-specific operations on the qubits (layer 4). 

An extensive set of high-performance compilers exist for logical- \cite{litinski2019game, cho2026accelerating, bharadwaj2026c, sethi2025rescq, yoder2025tour, tan2024sat, molavi2025dependency, watkins2024high} and physical-level \cite{qiskit, younis2021berkeley, campbell2023superstaq, suau2026tqec} circuit optimization. In contrast, far fewer works investigate the lowering step from circuits to assembly-level quantum-classical instructions \cite{ittah2022qiro, mccaskey2021mlir, filippov2026architecting}. ARIES \cite{filippov2026architecting} lowers logical circuits through an ISA hierarchy to analyze performance considerations at each level, but it requires a custom, in-house compiler that is closed-source. On the other hand, QIRO \cite{ittah2022qiro} and Q-MLIR \cite{mccaskey2021mlir} extend mature compilation toolchains like LLVM \cite{lattner2004llvm} and MLIR \cite{lattner2021mlir} to inherit existing classical instruction optimizations. QIRO showcases this advantage via optimization passes over a value-semantic MLIR representation of circuits but does not provide lowerings from high-level circuit representations (e.g., OpenQASM3 \cite{cross2022openqasm}) into its MLIR dialect. Q-MLIR can lower OpenQASM3 to its MLIR dialect, and with tools like XACC \cite{mccaskey2020xacc} can further lower into executable instructions, but it does not perform optimization passes. 

Clearly, as shown in Tab. \ref{tab:related}, gaps exist in all these tools that, collectively, fragment the end-to-end quantum compilation stack. Furthermore, none of these compilers consider vectorizing quantum instructions to exploit SIMD logical decompositions and, thus, leave significant optimizations on the table to reduce instruction overheads and parallelize hardware execution.

\subsection{Instruction Set Architectures} \label{sec:bg-isa}

\begin{table}
  \centering
  \caption{Comparison of Q-CAST with prior works. Only Q-CAST satisfies all requirements, providing an end-to-end toolchain for compilation and simulation of FTQC programs.}
  \vspace{-0.25cm}
  \label{tab:related}
  \footnotesize
  \setlength{\tabcolsep}{3pt}
  \renewcommand{\arraystretch}{1.05}
  \renewcommand{\tabularxcolumn}[1]{m{#1}}   
  \newcommand{\hd}[1]{\begin{tabular}[c]{@{}c@{}}#1\end{tabular}}
  \newcommand{\yes}{\textbf{\textcolor{darkgreen}{\ding{52}}}}
  \newcommand{\no}{\textcolor{red}{\ding{56}}}
  \newcommand{\some}{\textcolor{orange}{$\mathbf{\circ}$}}
  \newcommand{\lab}[2]{\begin{tabular}{@{}l@{}}#1\\[-1pt]\parbox[t]{1.5cm}{\scriptsize\raggedright #2}\end{tabular}}
  \begin{tabularx}{\columnwidth}{@{}>{\raggedright\arraybackslash}Xccccc@{}}
    \toprule
         & \multicolumn{2}{c}{\textbf{Compiler?}}
      & \multirow{3}{*}{\textbf{Vectorization?}} & \multicolumn{2}{c}{\textbf{Program Sim.?}} \\
    \cmidrule(lr){2-3}\cmidrule(lr){5-6}
    & \hd{Circuit\\opt.?} & \hd{Circuit\\lowering?} &  & Classical? & Quantum? \\
    \midrule
    \lab{Logical transpilers}{\cite{litinski2019game, cho2026accelerating, bharadwaj2026c, sethi2025rescq, yoder2025tour, tan2024sat, molavi2025dependency, watkins2024high}}        &  \yes & \no & \no & \no & \no \\
    \lab{Physical transpilers}{\cite{qiskit, younis2021berkeley, campbell2023superstaq, suau2026tqec}}       &  \yes & \no & \no  & \no & \no \\
    \lab{Assembly compilers}{\cite{mccaskey2021mlir, ittah2022qiro, filippov2026architecting}}       &  \some & \some & \some  & \some & \some  \\
    \lab{Resource estimators}{\cite{gidney2021factor, gidney2025factor, cain2026shor, webster2026pinnacle, tripier2026fault, yoder2025tour, pappalardo2026shors}}      &  \no & \no & \no & \no & \yes \\
    \lab{Classical FTQC}{simulators \cite{byun2022xqsim, filippov2026architecting}} & \no & \no & \yes & \yes & \no \\
    \lab{Quantum ISAs}{\cite{fuEQASMExecutableQuantum2019, butkoUnderstandingQuantumControl2020a, zhangClassicalArchitectureDigital2023, guoHiSEPQHighlyScalable2023, taoQtenonLowLatencyArchitecture2025, zhaoDistributedHISQDistributedQuantum2025}}             &  \no & \no & \some & \no & \no \\
    \midrule
    \textbf{Q-CAST}       &  \yes & \yes & \yes & \yes  & \yes \\
    \bottomrule
    \multicolumn{6}{@{}l}{\yes = yes, \no = none, \some = some}
  \end{tabularx}
  \vspace{-0.5cm}
\end{table}

The choice of ISA to compile down to is a critical design decision impacting layers both above and below it in the compute stack. For the compiler, it strongly influences the types of optimizations that are possible, while for the microarchitecture, it specifies what functions it must support. Ideally, an FTQC ISA includes both classical and quantum instructions in support of tight feedback loops, encodes a suitably large addressing space of many thousands of qubits, generalizes well across applications, and inherits support from mature, performant classical compilation toolchains.

While a wide variety of quantum-classical ISAs have been proposed \cite{fuEQASMExecutableQuantum2019, butkoUnderstandingQuantumControl2020a, zhangClassicalArchitectureDigital2023, guoHiSEPQHighlyScalable2023, taoQtenonLowLatencyArchitecture2025, zhaoDistributedHISQDistributedQuantum2025}, they each fail one or more FTQC design criteria. These include limited qubit addressability \cite{fuEQASMExecutableQuantum2019, guoHiSEPQHighlyScalable2023}, restriction to fixed system topologies \cite{fuEQASMExecutableQuantum2019, zhangClassicalArchitectureDigital2023}, or designs tailored only to specific applications \cite{taoQtenonLowLatencyArchitecture2025} that lack generalizability. Furthermore, most define custom classical instructions \cite{fuEQASMExecutableQuantum2019, guoHiSEPQHighlyScalable2023, taoQtenonLowLatencyArchitecture2025, zhaoDistributedHISQDistributedQuantum2025} requiring highly customized compiler toolchains.

QUASAR and qV \cite{butkoUnderstandingQuantumControl2020a} are examples of more general ISAs that, by extending the open-source, classical RISC-V ISA \cite{waterman2014risc}, can be integrated within mature, well-established toolchains. QUASAR extends RISC-V's RV32I specification with a small set of scalar quantum instructions for qubit gates, resets, and measurements, while qV extends both RV32I and RISC-V's classical vector extension, RVV \cite{riscvvspec10}, to define vector quantum instructions for parallel execution. However, both are only evaluated on noisy intermediate-scale quantum (NISQ) benchmarks that lack active QEC. QUASAR also has an immediate addressing mode with too small a qubit address space for FTQC, while qV includes a multiple-instruction, multiple-data (MIMD) \cite{flynn1966very} instruction that doesn't fit FTQC program structure. No compiler is provided which leads to program inefficiencies like loading qubit operands from memory into vector registers for \textit{every} qV instruction. Thus, while qV serves as a motivating starting point to explore vectorization in the FTQC setting, additional ISA development is needed for high performance.

\begin{figure*}[ht!]
    \centering
    \includegraphics[width=\linewidth]{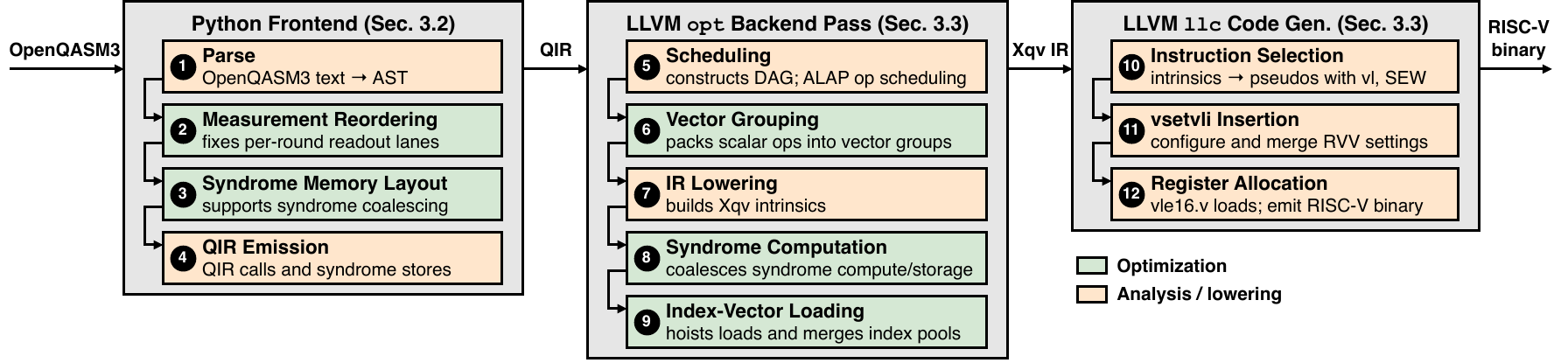}
    \vspace{-0.5cm}
    \caption{End-to-end flow, from OpenQASM3 circuit to RISC-V executable, of the Xqs/Xqv compiler with its ordered sequence of optimization and lowering passes.}
    \label{fig:compiler}
    \Description{}
    \vspace{-0.35cm}
\end{figure*}

\subsection{Resource Estimation \& Simulation} \label{sec:bg-simulation}
Beyond the ability to represent programs in a hardware-compatible way, understanding resource costs and identifying optimization opportunities requires a sophisticated architectural simulator. To date, however, simulation and resource estimation tools have suffered from a division between the classical and quantum communities.

On the quantum side, complex resource estimates have been conducted for a variety of large-scale FTQC programs, leading to a cascade of quantum optimizations and claims about reductions in resource requirements and application runtimes \cite{gidney2021factor, gidney2025factor, cain2026shor, webster2026pinnacle, tripier2026fault, yoder2025tour, pappalardo2026shors}. However, these estimators only analyze programs at the logical level, treating the classical compute as a blackbox while ignoring their resource costs and additional overheads they may incur. 
Therefore, it remains unclear whether the classical assumptions these estimators rely on are achievable in practice. Additionally, classical overheads directly influence quantum resource costs themselves \cite{khalid2025impacts}, so these overheads must be rigorously evaluated.

On the classical side, XQSim \cite{byun2022xqsim} and ARIES \cite{filippov2026architecting} simulate classical control for FTQC, but XQSim's Verilog-level design simulation is more suited for finetuning a settled microarchitecture than for flexible and rapid design space exploration. ARIES uses a closed-source simulator that, to the best of our knowledge, relies on analytical models rather than traced architectural execution. Thus, it only reports high-level power and bandwidth metrics rather than emergent runtime behaviors. Many simulators for CPUs \cite{binkert2011gem5, austin2002simplescalar}, multi-core systems \cite{bakhoda2009analyzing}, memory systems \cite{kim2015ramulator, li2011cacti}, and ASICs \cite{karandikar2018firesim} capture these behaviors via clock-cycle-level architectural modeling, positioning them as natural candidates for modeling classical costs in FTQC systems. However, none of them understand quantum instruction semantics, nor do they provide models for control electronics.
\section{Compiler Design}
We begin with the design of a compiler which takes as input physical circuits describing logical gates in OpenQASM3 format \cite{cross2022openqasm} and, exploiting the SIMD structure of these circuits, outputs a stream of vectorized quantum and classical assembly instructions. To take full advantage of existing, mature classical compilation toolchains, we implement our compiler as a plugin to LLVM \cite{lattner2004llvm} that can target modified scalar or vector quantum extensions to the RISC-V ISA. We first detail the ISA semantics, and then describe the compiler's lightweight Python frontend and LLVM backend.

\subsection{Modified ISA Extensions}
Our compiler (Fig. \ref{fig:compiler}) targets modified qV and QUASAR instruction set extensions \cite{butkoUnderstandingQuantumControl2020a} which we refer to as Xqv and Xqs, respectively, shown in Tab. \ref{tab:encodings}. The main deviations from the original specifications include moving instructions into RISC-V's \texttt{custom-0} opcode space to avoid collisions with other extensions and maintain compatibility with external tooling, defining separate encodings for qubit reset and measurement, shifting instruction field locations to simplify instruction decoding, and removing QUASAR's immediate addressing mode and qV's MIMD \texttt{vqqg} instruction.

The Xqv extension has instructions for qubit reset (\texttt{vqr}), gates (\texttt{vqqi}), and measurement (\texttt{vqm}). \texttt{vqqi}'s 5-bit \texttt{gate} field supports up to 32 discrete single- and two-qubit gate types. Source vector registers (\texttt{vs*}) contain lanes of physical qubit indices to enable SIMD parallel execution. These indices are loaded from memory using RVV $\texttt{vle*}$ instructions. \texttt{vqm} stores up to 32 readout bits into a scalar destination register (\texttt{rd}) to complete parallel readout, with bit \texttt{rd[i]} holding the measurement outcome of the qubit at lane $i$ of the vector source register.

While vector register size, \texttt{VLEN}, is set at design time, register organization is set dynamically using RVV's control status registers (CSRs). These CSRs store the selected element width (\texttt{SEW}), active vector length (\texttt{vl}), and register grouping (\texttt{LMUL}) parameters, all of which can be modified with one RVV \texttt{vsetvl*} instruction. We fix $\texttt{SEW}=16$ to obtain an address space of $2^{16}=65,536$ qubits\footnote{While \texttt{SEW} can be chosen differently, we believe our choice is comfortably sufficient for any practical FTQC node.}. The available parallelism is $\texttt{VLMAX} = \frac{\texttt{VLEN}}{16} \cdot \texttt{LMUL}$, but \texttt{vl} sets the parallelism actually used in a given vector instruction. Refer to \cite{riscvvspec10} for more details on RVV parameters.

The Xqs extension is only used as a scalar baseline against which to evaluate Xqv. It shares similar encodings but includes separate single- (\texttt{qssq}) and two-qubit (\texttt{qstq}) gate instructions. Scalar registers store both qubit indices (\texttt{rs*}) and single-bit readouts (\texttt{rd}). In what follows, we focus on compiler passes for the Xqv extension, but any lowering stages also apply to Xqs.

\begin{table}[t]
  \centering
  \caption{Instruction encodings for the Xqv and Xqs extensions which use the custom-0 opcode space (bits 6:0 = \texttt{0001011}).}
  \vspace{-0.25cm}
  \label{tab:encodings}
  \footnotesize
  \setlength{\tabcolsep}{3pt}
  \renewcommand{\arraystretch}{0.92}
  \begin{tabular}{@{}c@{\hspace{4pt}}lcccccc@{}}
    \toprule
    & & \textbf{31:27} & \textbf{26:25} & \textbf{24:20}
      & \textbf{19:15} & \textbf{14:12} & \textbf{11:7} \\
    \midrule
    \multirow{3}{*}{\rotatebox{90}{\textbf{Xqv}}}
    & \texttt{vqr\ \ vs1,vs2}   & 00000 & 00 & vs2   & vs1 & 000 & 00000 \\
    & \texttt{vqqi vs1,vs2,gate}   & gate     & 00 & vs2   & vs1 & 001 & 00000 \\
    & \texttt{vqm\ \ rd,vs1}    & 00000 & 00 & 00000 & vs1 & 011 & rd    \\
    \midrule
    \multirow{4}{*}{\rotatebox{90}{\textbf{Xqs}}}
    & \texttt{qsr\ \ rs1}       & 00000 & 00 & 00000 & rs1 & 100 & 00000 \\
    & \texttt{qssq rs1,gate}       & gate     & 00 & 00000 & rs1 & 101 & 00000 \\
    & \texttt{qstq rs1,rs2,gate}   & gate     & 00 & rs2   & rs1 & 110 & 00000 \\
    & \texttt{qsm\ \ rd,rs1}    & 00000 & 00 & 00000 & rs1 & 111 & rd    \\
    \bottomrule
  \end{tabular}
  \vspace{-0.5cm}
\end{table}

\subsection{Compiler Frontend}
The compiler's frontend is implemented as a lightweight Python module. \step{1} Initially, it converts the input circuit to an abstract syntax tree (AST), where each node contains metadata associated with a given OpenQASM3 operation from the circuit (e.g., register declarations, gates, etc.) and edges describe structural relations between those operations. This AST format is much simpler to parse compared to the textual circuit description. When targeting Xqv, the frontend then performs two transformation passes over the circuit AST. For both Xqv and Xqs, it executes a lowering pass.

\begin{figure}[t]
    \centering
    \includegraphics[width=0.95\columnwidth]{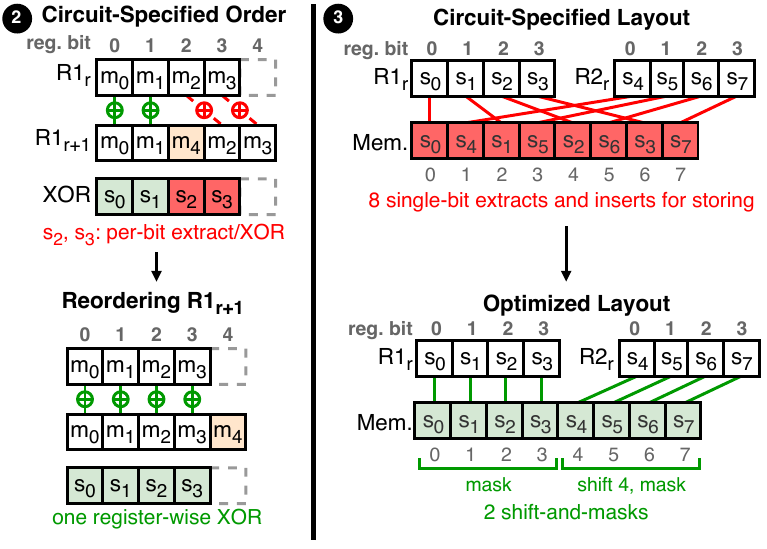}
    \vspace{-0.25cm}
    \caption{Frontend optimizations: (left) Measurement re-ordering and (right) syndrome memory layout.}
    \label{fig:frontend-opt}
    \vspace{-0.5cm}
\end{figure}

\step{2} \textbf{Measurement Reordering.} The first transformation is a \textit{\ul{measurement reordering}} optimization (Fig. \ref{fig:frontend-opt}, left). The compiler maps each measured ancilla to the first SM round in which it is measured. It then reschedules every run of consecutive measurement operations in the circuit according to this mapping such that, if two ancillas, $a_1$ and $a_2$, are measured during the same run, and $a_1$ was first measured in an earlier round than $a_2$, then $a_1$'s measurement within that run will be rescheduled ahead of $a_2$'s. This helps the backend place ancillas in the same lane within a \texttt{vqm} source register in each SM round, even as new ancilla measurements are introduced during computation. Consequently, their measurement results ($m_i$s in Fig. \ref{fig:frontend-opt}) occupy consistent bit positions within each destination register. Since syndromes are typically built from XORs of ancilla measurements across consecutive SM rounds, this ordering enables the backend to promote individual syndrome XORs into grouped register-wise XORs.

\step{3} \textbf{Syndrome Memory Layout.} The second transformation is a \textit{\ul{syndrome memory layout}} optimization (Fig. \ref{fig:frontend-opt}, right) that improves the efficiency of storing syndromes to shared decoder memory. Following the register-wise XORs enabled in the first pass, each syndrome must be moved from its bit position in a register to an assigned bit position within a word of memory shared with the QEC decoder. If a run of contiguous syndromes in a register is assigned consecutive destination bits in a single memory word, the entire run can be moved with one shift and mask. This is similar to memory coalescing on GPUs, where warp accesses are combined into a single transaction when consecutive threads access consecutive, aligned addresses. Otherwise, each syndrome must be extracted and inserted individually. While register-to-memory data alignment fits naturally to circuits with static structure (e.g., logical memory), circuits like lattice surgery complicate this structure. Therefore, to promote packing whole groups of bits at once, the frontend modifies the layout of data in shared decoder memory to match the order in which syndromes are computed within registers. Since this layout is set at compile time, it can be shared with the decoder in advance, providing both sides a consistent view of the memory region.

\step{4} Following these transformations, the frontend makes a final pass over the AST to emit LLVM-compatible IR for the backend. Classical operations are trivially lowered to their LLVM IR equivalents. We use the Quantum Intermediate Representation (QIR) \cite{QIRSpec2021} to lower quantum operations into a set of forward-defined intrinsic functions (\texttt{\_\_quantum\_\_qis\_\_*}) and qubits and measurement results into opaque \texttt{Qubit*} and \texttt{Result*} pointers, respectively, indexed by the qubit values from the circuit. The translation rules are summarized in Tab. \ref{tab:qasm2qir}. Qubit gates and resets have one-to-one mappings, and measurements require first measuring a qubit into a \texttt{Result*} (\texttt{\%r}$_m$) and then de-referencing it into an LLVM \texttt{i1} value (\texttt{\%b}). OpenQASM3 barriers delineate SM round boundaries, so they trigger stores to shared decoder memory. \texttt{@\_\_qv\_store\_decoder} stores syndrome words to memory, \texttt{@\_\_qv\_set\_ready} atomically sets a ready flag signaling the decoder to consume syndromes, and the QIR barrier function ends the SM round.

\begin{table}[t]
  \centering
  \caption{Frontend lowering of OpenQASM3 operations to QIR.
    \texttt{\%q}$_n$ and \texttt{\%r}$_m$ denote \texttt{ptr inttoptr (i64 $n$ to
    ptr)}.}
  \label{tab:qasm2qir}
  \vspace{-0.25cm}
  \footnotesize
  \setlength{\tabcolsep}{5pt}
  \newcommand{\q}[1]{\texttt{#1}}
  \begin{tabular}{@{}lll@{}}
    \toprule
     & \textbf{OpenQASM3} & \textbf{QIR} \\
    \midrule
    \textbf{1Q gate} & \q{h q[i];}
      & \q{@\_\_quantum\_\_qis\_\_h\_\_body(\%q$_n$)} \\
    \textbf{2Q gate} & \q{cx q[i], q[j];}
      & \q{@\_\_quantum\_\_qis\_\_cnot\_\_body(\%q$_n$, \%q$_{n'}$)} \\
    \midrule
    \textbf{Meas.} & \q{c[k] = measure}
      & \q{@\_\_quantum\_\_qis\_\_mz\_\_body(\%q$_n$, \%r$_m$)} \\
    &   \  \ \ \ \ \ \ \ \ \ \ \ \ \ \q{q[i];} & \q{\%b = @\_\_quantum\_\_qis\_\_read\_result\_\_body(\%r$_m$)} \\
    \midrule
    \textbf{Reset} & \q{reset q[i];}
      & \q{@\_\_quantum\_\_qis\_\_reset\_\_body(\%q$_n$)} \\
    \midrule
    \textbf{Barrier} & \q{barrier;}
      & \q{@\_\_qv\_store\_decoder(i32 \%w, i32 $j$)} \\
    & & \q{@\_\_qv\_set\_ready(i32 $f$)} \\
    & & \q{@\_\_quantum\_\_qis\_\_barrier\_\_body()} \\
    \bottomrule
  \end{tabular}
  \vspace{-0.3cm}
\end{table}

\subsection{Compiler Backend} \label{sec:compiler-backend}
The compiler backend receives the program IR to perform further optimizations, most importantly the vectorization of quantum operations, and lowers it into machine instructions. Real code examples are provided in Fig. \ref{fig:backend}. Xqs does not benefit from the new optimizations in the backend, but its lowering process mirrors Xqv's.

\step{5} \textbf{Scheduling.} The backend is implemented as an LLVM function pass executed over the IR output from the frontend. The pass divides each basic block into segments at QIR \texttt{barrier} locations such that each segment contains the quantum operations for one SM round. Each segment is parsed in program order to construct a directed acyclic graph (DAG) that links each quantum operation to its previous dependencies. The backend then layers execution using an as-late-as-possible (ALAP) scheduling policy to schedule each operation in its latest possible layer while respecting the instruction dependencies defined by the DAG. The DAG ensures a qubit is never part of two operations within the same layer.

\step{6} \textbf{Vector Grouping.}
Once operations are scheduled into layers, the backend executes a \textit{\ul{vectorization}} optimization in which it searches greedily within each layer for operations to pack into vector groups. Each operation is added to a group of the same type if it exists and is not full. Otherwise, a new group is started for that operation type. Group size is determined by the instruction semantics and RVV settings. Two-qubit \texttt{vqqi} instructions place controls in \texttt{vs1} and targets in \texttt{vs2}, so one operation fits per lane of the vector registers and the group size is capped at \texttt{VLMAX}. Single-qubit \texttt{vqqi} and \texttt{vqr} instructions can hold target qubits in both source registers, so they fit two operations per vector register lane, capping their group size at $2\cdot \texttt{VLMAX}$. \texttt{vqm} group sizes are restricted to 32 to ensure all readout bits fit in the destination register.

\step{7} \textbf{IR Lowering.}
We expose Xqv instructions to LLVM using intrinsics marked with side-effects, allowing us to reuse LLVM's existing RVV code generation logic while preserving quantum program order. Each vector group is lowered to an intrinsic with 16-bit qubit indices; these indices are compile-time constants loaded from constant pools stored in data memory. The backend can be configured to set LMUL dynamically using each group's size, enabling a single vector intrinsic to implicitly address multiple source registers. Additionally, each QIR \texttt{read\_result} is replaced by a shift and truncate that extracts the outcome's bit from its \texttt{vqm} destination register.

\step{8} \textbf{Syndrome Computation.}
After lowering, each syndrome is an XOR of bits extracted via shifts and truncates of \texttt{vqm} destination registers. These are then packed together into memory words and stored to shared decoder memory according to its specified layout. The backend traces generated chains of XORs to find where they combine bits at the same position in two different registers, promoting them into a single register-wide XOR. It then looks for runs of syndrome bits whose source register positions and destination memory positions follow a constant offset and stores them collectively with one shift and mask. Recall that the frontend measurement reordering and memory layout reorganization were used to increase these runs. Bits that cannot be promoted retain their per-bit packing.

\step{9} \textbf{Index-Vector Loading.}
Since each SM round primarily operates on the same set of qubits, memory access for qubit index constants exhibit strong temporal locality. Therefore, the backend supports a \textit{\ul{load hoisting}} optimization in which loads of the most frequently used qubit index pools are hoisted to the beginning of the program and kept resident in reserved vector registers. Additionally, we introduce a \textit{\ul{constant-pool merging}} optimization in which separate qubit index pools are merged into a single global one whose base address is held in a register. Vector load address computation then reaches each pool with a single \texttt{addi} instead of a \texttt{lui}/\texttt{addi} instruction pair. Both optimizations keep more data resident in registers, and as code distance and/or program size grow, increasing demand for registers can cause spills to the stack that offset their gains. To balance this tradeoff for register hoisting, the backend conservatively uses at most $32-2\cdot r_{peak}$ vector registers for hoisting, where $r_{peak}$ is the peak vector register pressure in the program.

\textbf{Code Generation.}
To lower the IR into RV32I+RVV+Xqs/Xqv machine code, we extend LLVM's RISC-V backend in \texttt{llc} with the new quantum instructions. \step{10} The instruction selector (ISel) lowers Xqv intrinsics to corresponding pseudo-instructions via TableGen patterns which specify their \texttt{vl} and \texttt{SEW}, enabling \step{11} LLVM's built-in \texttt{vsetvli} insertion pass to configure RVV settings and merge redundant settings. \step{12} Loads from index pools become \texttt{vle16.v} instructions, registers are allocated, and the final RISC-V binary is emitted.

\providecommand{\step}[1]{}
\definecolor{lstkw}{HTML}{1F4E9C}   
\definecolor{lsttype}{HTML}{2E7D32} 
\definecolor{lstid}{HTML}{8E24AA}   
\definecolor{lstreg}{HTML}{B35900}  
\definecolor{lstcom}{HTML}{8A8A8A}  
\definecolor{lstbad}{HTML}{C62828}  
\newcommand{\bad}[1]{{\color{lstbad}\##1}}  
\lstdefinestyle{be}{basicstyle=\fontsize{6}{6.5}\selectfont\ttfamily,
  columns=fixed, basewidth=0.5em, keepspaces=true, showstringspaces=false,
  frame=none, aboveskip=0pt, belowskip=0pt, framesep=0pt,
  numbers=left, numbersep=3pt, xleftmargin=8pt,
  numberstyle=\fontsize{5}{6.5}\selectfont\ttfamily\color{lstcom},
  alsoletter={.@\%},
  keywordstyle=\color{lstkw}, keywordstyle={[2]\color{lsttype}},
  keywordstyle={[3]\color{lstreg}}, keywordstyle={[4]\color{lstid}},
  commentstyle=\color{lstcom}, morecomment=[l]{\#}, morecomment=[l]{;},
  escapeinside={(*}{*)}}
\lstdefinestyle{beir}{style=be,
  morekeywords={call,constant,lshr,trunc,to},
  morekeywords={[2]void,ptr,i32,i16,i1,vscale,x},
  morekeywords={[4]@idx_c,@idx_t,@llvm.riscv.vle,@llvm.riscv.xqv.vqqi,
        @llvm.riscv.xqv.vqm,\%c,\%t,\%m,\%a,\%s1,\%b1}}
\lstdefinestyle{beasm}{style=be,
  morekeywords={vle16.v,vqqi,vqm,vqr,vsetivli,lui,addi,xor,slli,andi,srli,
                or,sw,fence,cnot},
  morekeywords={[2]e16,m1,ta,ma},
  morekeywords={[3]zero,v8,v9,v10,v11,v19,v20,v22,a0,a1,a2,a3,a4,a5,t5},
  morekeywords={[4].Lpool,.Lidx0,.Lidx1,.Lidx2,\%hi,\%lo}}
\newcommand{\pane}[2]{\par\noindent{\sffamily\fontsize{7}{8}\selectfont
  \textbf{(#1)}~#2\par}\vspace{0.5pt}}
\newcommand{\sub}[1]{{\sffamily\fontsize{6}{7}\selectfont\color{black!60}#1}\par}
\newcommand{\panerule}{\par\vspace{2.5pt}\hrule height 0.4pt\vspace{2pt}}
\begin{figure}[t]
  \centering
  \begin{minipage}{\columnwidth}\setlength{\parskip}{0pt}\fontsize{6}{6.5}\selectfont
  \pane{a}{Vector grouping \step{6}}
  \begin{minipage}[t]{0.44\linewidth}
    \sub{One ALAP layer of QIR calls}
\begin{lstlisting}[style=beasm,numbers=none,xleftmargin=0pt]
cnot(q2,q5)   cnot(q10,q8)
cnot(q6,q3)   cnot(q9,q11)
cnot(q14,q16) cnot(q4,q1)
\end{lstlisting}
  \end{minipage}\hfill
  \begin{minipage}[t]{0.54\linewidth}
    \sub{One \texttt{vqqi} group (gate 16 = CNOT, \texttt{vl} = 6)}
    {\fontsize{6}{6.5}\selectfont\ttfamily\setlength{\tabcolsep}{2.2pt}%
    \begin{tabular}[t]{@{}l*{6}{r}@{}}
      \color{lstcom}lane & \color{lstcom}0 & \color{lstcom}1 & \color{lstcom}2
        & \color{lstcom}3 & \color{lstcom}4 & \color{lstcom}5 \\
      \color{lstreg}vs1\color{lstcom}~controls & 2 & 10 & 6 & 9 & 14 & 4 \\
      \color{lstreg}vs2\color{lstcom}~targets & 5 & 8 & 3 & 11 & 16 & 1 \\
    \end{tabular}}
  \end{minipage}
  \panerule
  \pane{b}{IR lowering to Xqv intrinsics \step{7}}
\begin{lstlisting}[style=beir]
@idx_c = constant <6 x i16> <2,10,6,9,14,4>
@idx_t = constant <6 x i16> <5,8,3,11,16,1>
%c = call <vscale x 4 x i16> @llvm.riscv.vle(ptr @idx_c, i32 6)
%t = call <vscale x 4 x i16> @llvm.riscv.vle(ptr @idx_t, i32 6)
call void @llvm.riscv.xqv.vqqi(%c, %t, i32 16, i32 6) ; CNOT x6
%m  = call i32 @llvm.riscv.xqv.vqm(%a, i32 4)         ; 4 readouts
%s1 = lshr i32 %m, 1                      ; read_result of lane 1
%b1 = trunc i32 %s1 to i1
\end{lstlisting}
  \panerule
  \pane{c}{Load hoisting \step{9}}
  \begin{minipage}[t]{0.49\linewidth}
    \sub{\textbf{Before:} \texttt{v10} overwritten, indices reloaded}
\begin{lstlisting}[style=beasm]
vle16.v v10,(a0)   # q4,6,10,12
vqqi    v10,v8,1   # H
vle16.v v10,(a2)   # CNOT ctrls
vle16.v v11,(a3)   # CNOT tgts
vqqi    v10,v11,16 # CNOT
vle16.v v10,(a0)   (*\bad{ q4,... reload}*)
vqqi    v10,v8,1   # H
\end{lstlisting}
  \end{minipage}\hfill
  \begin{minipage}[t]{0.49\linewidth}
    \sub{\textbf{After:} loaded once and reserved}
\begin{lstlisting}[style=beasm]
vle16.v v8,(a0)    # q4,6,10,12
vle16.v v10,(a2)   # CNOT ctrls
vle16.v v11,(a3)   # CNOT tgts
  ...              # each round:
vqqi    v8,v20,1   # H
vqqi    v10,v11,16 # CNOT
vqqi    v8,v20,1   # H
\end{lstlisting}
  \end{minipage}
  \panerule
  \pane{d}{Constant-pool merging \step{9}}
  \begin{minipage}[t]{0.49\linewidth}
    \sub{\textbf{Before:} one address pair per pool}
\begin{lstlisting}[style=beasm]
lui  a0,%hi(.Lidx0)
addi a0,a0,%lo(.Lidx0)
vle16.v v8,(a0)
lui  a0,%hi(.Lidx1)    (*\bad{ 2nd lui/addi}*)
addi a0,a0,%lo(.Lidx1)
vle16.v v9,(a0)
lui  a0,%hi(.Lidx2)    (*\bad{ 3rd lui/addi}*)
addi a0,a0,%lo(.Lidx2)
vle16.v v10,(a0)
\end{lstlisting}
  \end{minipage}\hfill
  \begin{minipage}[t]{0.49\linewidth}
    \sub{\textbf{After:} one base + one \texttt{addi} per pool}
\begin{lstlisting}[style=beasm]
lui  a0,%hi(.Lpool)
addi a0,a0,%lo(.Lpool)
vle16.v v8,(a0)    # .Lidx0
addi a1,a0,64
vle16.v v9,(a1)    # .Lidx1
addi a1,a0,128
vle16.v v10,(a1)   # .Lidx2
\end{lstlisting}
  \end{minipage}
  \panerule
  \pane{e}{Machine code (excerpt of one SM round) \step{10}--\step{12}}
  \begin{minipage}[t]{0.49\linewidth}
\begin{lstlisting}[style=beasm]
vsetivli zero,6,e16,m1,ta,ma
vqqi     v10,v11,16 # CNOT
  ...
vsetivli zero,4,e16,m1,ta,ma
vqm      a4,v8      # X ancillas
  ...
vqm      a5,v22     # Z ancillas
\end{lstlisting}
  \end{minipage}\hfill
  \begin{minipage}[t]{0.49\linewidth}
\begin{lstlisting}[style=beasm,firstnumber=8]
xor  a1,a5,a1  # vs. last round
xor  a0,a4,a0
slli a1,a1,28  # Z: bits 4-7
andi a0,a0,15  # X: bits 0-3
srli a1,a1,24
or   a0,a0,a1
sw   a0,4(a3)  # syndrome word
\end{lstlisting}
  \end{minipage}
  \end{minipage}
  \vspace{-0.25cm}
  \caption{Real examples of backend lowering and optimization passes for the $d=3$ surface code
    (\texttt{VLEN} = 512).}
  \label{fig:backend}
  \Description{Five stacked panes of code listings showing each backend step.}
  \vspace{-0.5cm}
\end{figure}
\section{gem5 Extension}
Next, we describe how we simulate execution of quantum programs using our quantum-classical ISA. gem5 \cite{binkert2011gem5} emerges as a natural candidate to accomplish this, since it already provides RISC-V CPU models to simulate RV32I and RVV instructions and supports modular extension with custom simulation objects. Hence, we build a host CPU model by extending the RISC-V \texttt{MinorCPU} to decode and execute Xqs/Xqv instructions along a quantum-specific datapath, we implement a parameterized QuantumController simulation object to model control electronics, and we define a lightweight interface between the two for communication. Importantly, while we make some general design choices throughout this text, the extension itself is more general and can still serve as a useful template for alternate architectural designs. A more comprehensive list of design parameters is shown in Tab. \ref{tab:default}.

\subsection{Extended RISC-V CPU Model}
\begin{figure}
    \centering
    \includegraphics[width=0.95\columnwidth]{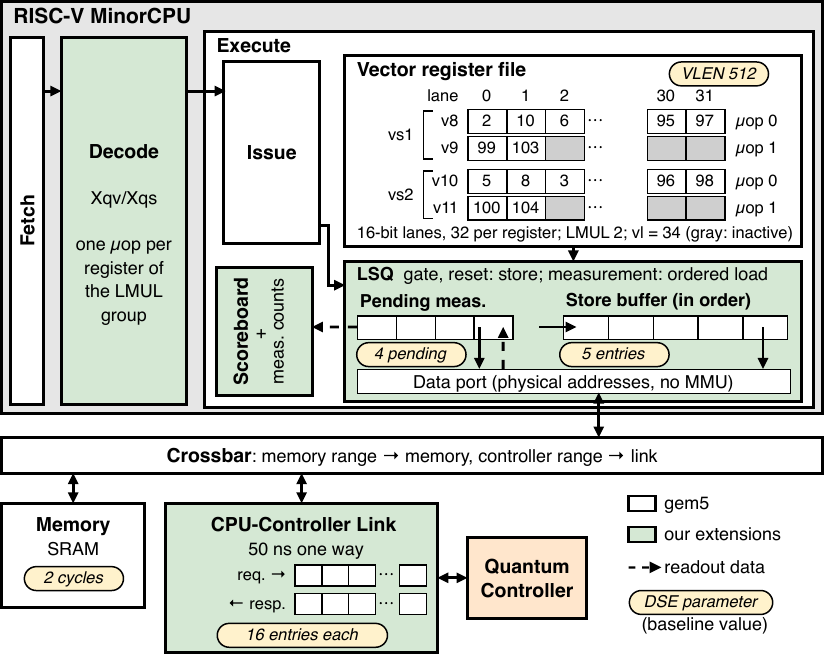}
    \vspace{-0.25cm}
    \caption{Architectural additions to the RISC-V Minor CPU model for quantum instructions.}
    \label{fig:cpu}
    \vspace{-0.25cm}
\end{figure}

As shown in Fig. \ref{fig:cpu}, we model the host CPU in gem5 by adding the Xqv/Xqs instructions to its RISC-V ISA and extending its in-order \texttt{MinorCPU}. The qubits themselves are controlled by a separate \texttt{QuantumController} model (Sec. \ref{sec:qc-controller}), so the CPU is only extended to correctly decode quantum instructions and provide a datapath through which qubit operations can be delivered to the controller.

\textbf{Instruction Decoding.}
We add new instruction classes for Xqs and Xqv instructions and expose them to the instruction decoder within the \texttt{custom-0} opcode space. For Xqv, gate and reset instructions contain multiple sets of vector registers in their source operands when $\texttt{LMUL}>1$. Therefore, the decoder first decomposes them into micro-ops per vector register based on their \texttt{LMUL} grouping. Namely, micro-op $i$ corresponds to the active lanes within the $i$-th register of each source operand. Since we chose to return measurement results into a 32-bit destination register, \texttt{vqm} is restricted to $\texttt{LMUL}=1$ and needs no decomposition.

\textbf{Execution.}
Quantum operations are executed externally on the quantum controller, so we model Xqs/Xqv instructions within the CPU as I/O requests using gem5's load/store semantics. Gates and resets are treated like stores, whereas measurements, which respond with data, are treated as strictly ordered, non-speculative loads. For design simplicity, they utilize the same load/store queue, store buffer, and data port as classical memory transactions. To distinguish between classical memory and \texttt{QuantumController} transactions, the controller is memory-mapped to a particular address range, and quantum instructions are addressed directly to its physical address range, bypassing the memory management unit (MMU). On the system interface, a crossbar handles routing classical memory transactions to the memory hierarchy and quantum transactions to the controller. When measurement data is returned, it is written back to the instruction's destination CPU register.

\textbf{Latency Hiding.}
Quantum instruction execution latency includes CPU pipeline delay, round-trip traversal of the CPU-controller link, and, for measurements, execution within the controller. In a naive implementation, the CPU would stall on each such instruction, blocking every instruction behind for this full round trip. In response, we utilize two techniques within the RISC-V CPU to hide this latency whenever possible. 

First, like normal stores, qubit gate and reset instructions are committed immediately once their requests enter the store buffer \cite{sorin2011primer}, allowing the CPU to move on to subsequent instructions. To preserve quantum program order, gates and resets leave the store buffer in order, while measurements wait for earlier gates and resets to be sent out from the store buffer. This is analogous to what device interconnects like PCIe \cite{pcisig70} do, where reads may not pass posted writes. Second, we allow measurement requests to commit right after they have been sent out by extending the CPU's scoreboard \cite{thornton1964parallel} with a per-register count of bounded pending measurements, similar to non-blocking loads \cite{kroft1998lockup,farkas1994complexity}. This allows independent instructions to continue executing, while dependent instructions, such as syndrome XORs, stall at issue until the readout data from the \texttt{QuantumController} has been written back to its register.

\subsection{Quantum Controller Model} \label{sec:qc-controller}
\begin{figure}
    \centering
    \includegraphics[width=0.95\columnwidth]{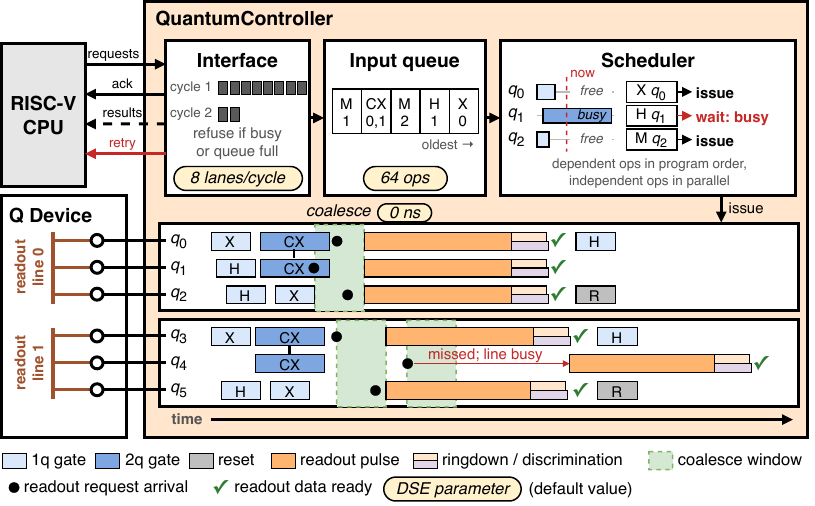}
    \vspace{-0.25cm}
    \caption{Proposed quantum controller model.}
    \vspace{-0.5cm}
    \label{fig:controller}
\end{figure}

To model execution of instructions on a superconducting quantum device, we add a highly configurable \texttt{QuantumController} simulation object to gem5, shown in Fig. \ref{fig:controller}. 

\textbf{Input Interface.}
The controller receives requests from the RISC-V CPU one at a time on a fixed-width interface. When requests exceed this width, they are accepted over multiple controller clock cycles. In the controller, accepted operations are buffered in an input queue until they are ready to be executed. For gates and resets, the controller immediately sends an acknowledgment response to the CPU, while for measurements, it only responds once the readout data has been acquired. The controller refuses new requests if its interface is busy with an earlier request or if request operations exceed the remaining capacity of the queue. This forces the CPU to retry the request later and models system backpressure.

\textbf{Execution.}
After an operation enters the input queue, a scheduler allows it to begin  execution as soon as all of its operands are ready. Critically, since requests arrive at the controller in program order, the scheduler ensures that operations on the same qubit execute in program order, while operations on different qubits can execute freely. As in prior work \cite{liu2026scalable, xu2023qubic, yoo202334, bardin201929}, each qubit is modeled as having its own set of control electronics, so gate and reset operations on different qubits can be overlapped without constraint.

On the other hand, groups of qubits share frequency-division multiplexed (FDM) readout lines \cite{liu2026scalable, xu2023qubic, heinsoo2018rapid, krinner2022realizing, gao2025establishing, arute2019quantum}, so although parallel readout can always be done \textit{across} lines, it is only possible \textit{within} a line if readout operations for that line's qubits start at the same time. However, if qubit operands that share a line are placed in different measurement requests, they cannot arrive at the controller at the same time. Therefore, it is possible that one of them is scheduled on the readout line before the other arrives, serializing their readout windows. To mitigate this, the \texttt{QuantumController} includes a \textit{readout coalescing} delay to start a readout window a fixed time after it is scheduled, allowing for other request operands to arrive and join the window.

\textbf{Quantum Device Modeling.}
Our model includes many configurable parameters describing the underlying quantum device and qubits. For example, durations are defined for gate, reset, and measurement. Single- and two-qubit gate durations can be specified on a per-gate basis, while measurement duration exposes parameters for readout pulse, ringdown, and qubit state discrimination latencies separately. The number of qubits per shared readout line can be tuned, and while, by default, qubits are mapped to shared readout lines in ascending order, alternative mappings can be used.

\subsection{Simulator User Interface}
gem5's extensive CPU and memory parameterization, together with our highly configurable \texttt{QuantumController} model, opens up a rich, complex design space. On the CPU and memory side, gem5 captures detailed simulation statistics that architects have historically used to measure their design's latency, throughput, and resource utilization. While useful, gem5 records statistics into a text file, which can be challenging to use for interpreting the dynamics of a program's execution, especially in a system balancing classical and quantum semantics simultaneously.

Therefore, we augment gem5's statistics collecting in two ways. First, we record execution traces within each component of our system. CPU traces record per-cycle information about each instruction, packet traces track request/response lifetimes and refusals, and controller traces collect per-gate and measurement information for every qubit. Second, while gem5 only records statistics in a text file, we expose simulation data via a lightweight web interface (\href{https://timeline-demos.github.io/timeline-demos/}{examples here}). The interface visualizes interactive timelines for system resource utilization, interconnect traffic, and per classical and quantum instruction execution. This data also automates certain analyses, such as runtime breakdowns, CPU stall sources and dependencies, and reasons for quantum request refusals.

Taken together, our extensions to gem5 provide a detailed, holistic view of the quantum and classical execution streams and accelerate design space exploration and identification of optimization opportunities for FTQC systems. 
\section{Evaluation}

\subsection{Methodology}
\textbf{Benchmark Suite.}
We use a benchmark suite (Tab. \ref{tab:benchmarks}) spanning QEC codes, logical operations, and code distances. We simulate memory (logical idling) using the surface code's N-Z \cite{tomita2014low}, BB code's 7-cycle IBM \cite{bravyi2024high}, and color code's off-the-hook \cite{kishony2026color} CNOT schedules. For the surface code, we include a set of logical primitives sufficient for executing universal FTQC programs: circuits for magic state cultivation (MSC) \cite{gidney2024magic} as well as from FTPrimitiveBench \cite{kan2026ftprimitivebench} for MZZ lattice surgery, a transversal logical Hadamard, and a logical S gate. Code distance is scaled well into the relevant FTQC range and captures circuits of various sizes and depths.

\begin{table}[t]
  \centering
  \caption{Benchmark suite used for evaluations. For magic state cultivation (MSC), $d_c$ is the initial color code distance, while $d$ is the distance of the code after the escape stage.}
  \vspace{-0.25cm}
  \label{tab:benchmarks}
  \footnotesize
  \setlength{\tabcolsep}{2.5pt}
  \renewcommand{\arraystretch}{1.05}
  \newcommand{\codelabel}[1]{\rotatebox[origin=c]{90}{
    \begin{tabular}{@{}c@{}}#1\end{tabular}}}
  \newcommand{\code}[2]{\multirow{#1}{*}{\codelabel{#2}}}
  \newcommand{\codeone}[1]{\codelabel{\,#1\,}}
  \begin{tabular}{@{}c@{\hspace{3pt}}lcccc@{}}
    \toprule
    & \textbf{Benchmark} & \textbf{Rounds} & $\mathbf{d}$ & \textbf{Qubits} & \textbf{Operations} \\
    \midrule
    \code{5}{\textbf{Surface}\\\cite{kan2026ftprimitivebench}}
    & Memory ($Z$ basis)   & $d$      & 3--15   & 17--449  & 165--24.6k \\
    & MZZ lattice surgery  & $d{+}2$  & 3--15   & 41--929  & 625--57.5k \\
    & Transversal H        & $d{+}1$  & 3--15   & 17--449  & 278--28.1k \\
    & S gate               & $d{+}3$  & 3--15   & 44--950  & 1.0k--68.7k \\
    & MSC ($d_c{=}5$)      & 19    & 11--15  & 255--463 & 11.6k--20.1k \\
    \midrule
    \codeone{\textbf{BB}\\\cite{bravyi2024high}}
    & Memory ($Z$ basis)   & $d$      & 6, 10, 12 & 144--288 & 4.1k--15.9k \\
    \midrule
    \codeone{\textbf{Color}\\\cite{kishony2026color}}
    & Memory ($Z$ basis)   & $d$      & 3--15   & 13--337  & 142--22.8k \\
    \bottomrule
  \end{tabular}
  \vspace{-0.15cm}
\end{table}

\begin{table}[t]
  \centering
  \caption{Default device and system parameters with citations for literature-derived values, and parameters for the hardware cost model. $^*$= gem5 defaults.}
  \vspace{-0.5cm}
  \label{tab:default}
  \footnotesize
  \newcommand{\grp}[1]{\multicolumn{2}{@{}l}{\textbf{#1}}}
  \begin{tabular}[t]{@{}l@{}}
  \begin{tabular}[t]{@{}ll@{}}
    \toprule
    \multicolumn{2}{@{}c@{}}{\textbf{Default Device (superconducting)}} \\
    \midrule
    \grp{Gate Durations (ns)} \\
    H \cite{acharya2024quantum} & 18 \\
    X, Y \cite{acharya2024quantum} & 35 \\
    Z, S, S$^\dagger$, T, T$^\dagger$ \cite{mckay2017efficient, krantz2019quantum} & 0 (virtual) \\
    CNOT, CZ \cite{acharya2024quantum} & 37 \\
    Reset \cite{lacroix2025scaling, google2023suppressing} & 160 \\
    \midrule
    \grp{Measurement} \\
    Readout pulse \cite{lacroix2025scaling} & 485\,ns \\
    Line occupancy \cite{lacroix2025scaling} & 600\,ns \\
    Discrimination \cite{caune2026demonstrating, salathe2018low} & 120\,ns \\
    Qubits per line \cite{xu2023qubic, gao2025establishing, arute2019quantum} & 8\\
    \bottomrule
  \end{tabular} \vspace{0.25cm}\\[6pt]
  \begin{tabular}{@{}lrrr@{}}
    \toprule
    \multicolumn{4}{@{}c@{}}{\textbf{Hardware Cost Model}} \\
    \midrule
     & $\mathbf{b_i}$ & $\mathbf{p_i}$ & $\mathbf{k_i}$ \\
    \midrule
    \texttt{VLEN}                   & 128 & 2048 & 12 \\
    SRAM latency         &   2 &    1 &  6 \\
    Interface width &   8 &   64 &  5 \\
    Input queue           &  64 & 1024 &  4 \\
    Link buffer                   &  16 &   64 &  3 \\
    Store buffer                  &   5 &   64 &  2 \\
    \begin{tabular}[t]{@{}l@{}}Max.\ pending\\ measurements\end{tabular}
                        &   4 &   16 &  1 \\
    \bottomrule
  \end{tabular}
  \end{tabular}
  \hfill
  \begin{tabular}[t]{@{}ll@{}}
    \toprule
    \multicolumn{2}{@{}c@{}}{\textbf{Default Classical Hardware}} \\
    \midrule
    \grp{CPU} \\
    Clock frequency & 1\,GHz \\
    Store buffer size & 5 entries$^{*}$ \\
    Quantum requests in flight & 16 \\
    Max. Pending measurements & 4 \\
    \midrule
    \grp{Memory} \\
    Capacity & 512\,MiB \\
    Access time \cite{liu2026risc} & 2 cycles \\
    \midrule
    \grp{CPU--Controller Link} \\
    One-way latency \cite{liu2026risc, caldwell2025platform, khalid2025impacts} & 50\,ns \\
    Buffer size & 16$^{*}$ \\
    \midrule
    \grp{Quantum Controller} \\
    Clock \cite{liu2026risc, xu2023qubic, tholen2022measurement} & 500\,MHz \\
    Interface Width & 8 ops/cycle \\
    Input queue size & 64 ops \\
    Readout coalesce & 0 ns \\
    \bottomrule
  \end{tabular}
  \vspace{-0.25cm}
\end{table}

\begin{figure*}[h!]
    \includegraphics[width=0.95\textwidth]{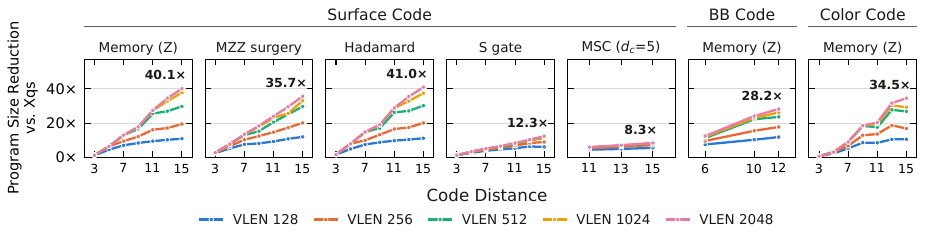}
    \vspace{-0.5cm}
    \caption{Program size reductions and distance scaling of the Xqv ISA and compiler optimizations across all benchmarks. Labels show reductions at each benchmark's largest code distance.}
    \vspace{-0.25cm}
    \label{fig:size-overall}
    \Description{}
\end{figure*}

\textbf{System and Cost Model.}
While our general framework is compatible with any qubit modality, we assume a superconducting quantum device due to its explicit full-system challenges. We assume a default set of parameters shown in Tab. \ref{tab:default} for the classical hardware and the quantum device that are used as seeds for our DSEs. Wherever possible, we take values from literature or use gem5 defaults. Otherwise, we set parameters to reasonable starting points. Critically, the exact values for both the system and device are not as important as our simulator's ability to vary them and observe meaningful differences in execution behaviors.

To show Pareto frontiers and structure the results of our DSEs, we adopt a high-level classical hardware complexity model similar to prior work \cite{mathews2025placing}. We assign a weight, $w_i$, and normalized cost, $c_i$, to each modified hardware parameter:
\begin{equation*}
  C_{hw} = 1 + \frac{\sum_i w_ic_i}{\sum_i w_i}, \qquad c_i = \frac{\log_2(q_i/b_i)}{\log_2(p_i/ b_i)}, \qquad w_i = k_i \log_2\left(\frac{p_i}{b_i}\right)
\end{equation*}
\noindent
$b_i$ and $p_i$ represent baseline and optimistic values for each parameter, and $k_i$ ranks how expensive improving that parameter is; these are shown in Tab. \ref{tab:default}. We make \texttt{VLEN} significantly more expensive to improve since it impacts the entire vector datapath. We use a log scale since most parameters are doubled or halved at each step. Each parameter's cost is 0 and 1 at its baseline and optimistic values, respectively. Eventually, our architectural model can be interfaced with more detailed power, area, and thermal models \cite{li2009mcpat, stan2003hotspot}, but this is beyond the current scope of this work.

\textbf{Experiments.}
To evaluate the compiler, we compile all benchmarks down to both the Xqs and Xqv ISAs. We directly compare final program binary size and compilation time to measure (1) how effective SIMD, vector encodings are in reducing physical instruction overheads, and (2) how much slowdown is incurred in our Xqv optimization passes. 

To showcase our simulator's performance, we conduct multiple, large-scale DSEs across the surface code benchmarks at $d=11,15$. First, we carry out benchmark-specific DSEs for Xqv and Xqs, fine-tuning system parameters to improve each benchmark's runtime individually. Then, for Xqv, we use per-benchmark tuned designs as starting points for a second DSE and find a system configuration which balances performance across all benchmarks simultaneously. Finally, we measure Xqv's speedup over Xqs when both are run on their best system designs.

\subsection{Compiler Performance}

\subsubsection{Program Size Reduction}
In Fig. \ref{fig:size-overall}, we show program size reduction across all benchmarks when targeting the Xqv ISA over the Xqs ISA for various \texttt{VLEN} settings. For Xqv, this program size includes both instructions as well as the additional data memory used to store qubit indices. 

Xqv significantly reduces program size, achieving a maximum overall reduction of 41.0$\times$ for the logical Hadamard gate and a geomean reduction of 24.8$\times$ at each benchmark's largest code distance. Clearly, the compiler's high performance shows that \textsb{SIMD FTQC program structure generalizes well, even across QEC codes.} In general, as code distance increases, the available parallelism within the circuits increases, and Xqv's improvements over Xqs grow. Improvements at lower settings of \texttt{VLEN} saturate earlier due to the more bounded parallelism Xqv can encode within instructions. Increasing \texttt{VLEN} removes this saturation.

\begin{figure}[t]
    \centering
    \includegraphics[width=0.8\columnwidth]{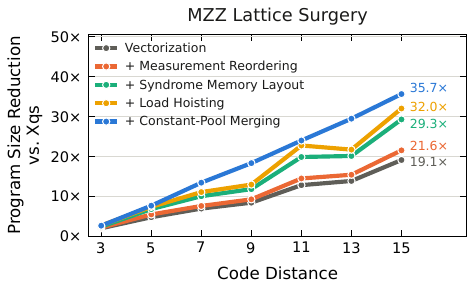}
    \vspace{-0.5cm}
    \caption{Breakdown of each compiler optimization's contribution to the reduction in Xqv program size at $\texttt{VLEN}=2048$ for the surface code MZZ benchmark.}
    \label{fig:size-ablation}
    \vspace{-0.25cm}
    \Description{}
\end{figure}

\begin{figure}[t]
    \centering
    \includegraphics[width=0.9\columnwidth]{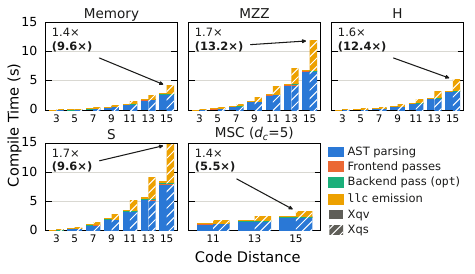}
    \vspace{-0.25cm}
    \caption{Compiler runtime breakdown and distance scaling for Xqv (solid) and Xqs (hashed). Labels show maximum speedups, with speedups excluding OpenQASM3 AST parsing shown in parentheses.}
    \label{fig:compile-time}
    \Description{}
    \vspace{-0.25cm}
\end{figure}

Xqv's benefits are lower for the S gate and MSC circuits, because both exhibit more heterogeneous structure. For the S gate, the $Y$-basis logical ancilla measurement \cite{gidney2024inplace} increases gate type variance and changes the round-to-round structure of syndromes, the latter of which challenges our measurement reordering and syndrome layout optimizations. For the MSC circuit, its syndrome structures also change, while its injection and cultivation stages feature sparse layers of gates. Despite these challenges, Xqv still achieves substantial reductions of 12.3$\times$ and 8.3$\times$, respectively.

\begin{figure*}[h!]
    \includegraphics[width=\textwidth]{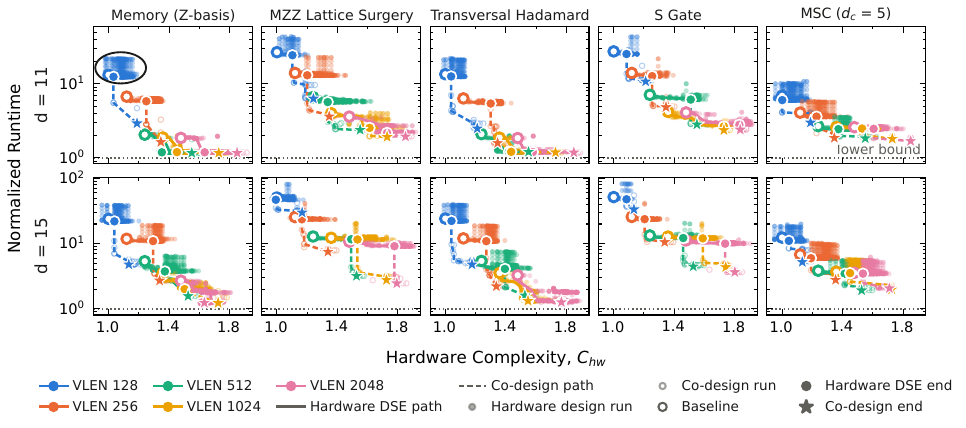}
    \vspace{-0.25cm}
    \caption{Hardware and co-design surface code DSEs for Xqv at (top) $d=11$ and (bottom) $d=15$. Different colors correspond to different \texttt{VLEN} settings. We show each benchmark's runtime normalized to its circuit lower bound.}
    \label{fig:xqv-dse}
    \Description{}
    \vspace{-0.25cm}
\end{figure*}

In Fig. \ref{fig:size-ablation}, we provide an example breakdown of contributions from the compiler's optimization passes for the surface code MZZ benchmark. Beyond the core vectorization optimization, the frontend's measurement reordering and syndrome layout yield an additional $\sim$10$\times$ reduction by avoiding bloated per-syndrome-bit register extraction, masking, and memory word packing operations, even as new syndromes are introduced during its merge step. Register hoisting and constant-pool merging add another $\sim$6$\times$ reduction by removing redundant memory load and address computation instructions. Notably, vectorization accounts for only $\sim$55\% of the overall program size reduction, indicating that \textsb{each proposed optimization is crucial for maximizing compiler performance.} 

\subsubsection{Compilation Time}
Fig. \ref{fig:compile-time} shows compiler runtime broken down into four phases. Between Xqv and Xqs, we observe that \textsb{vectorization actually improves the runtime of the compiler} up to 1.4-1.7$\times$ despite additional optimization overheads. Optimizations contribute negligibly to runtime, whereas \texttt{llc} grows linearly with program size. Since Xqv compresses the final machine instructions compared to Xqs, this term is sped up significantly. The most dominant contributor is initial AST parsing of the OpenQASM3 circuit, but this is because the \texttt{openqasm} Python library's \cite{qevedo_openqasm} circuit parser requires a Python runtime. A C++ parser would significantly reduce this overhead, yielding speedups closer to 5.5-12.4$\times$.

\subsection{Per-Benchmark DSEs}

\subsubsection{Xqv} \label{sec:per-bench-xqv}

Fig. \ref{fig:xqv-dse} shows per-benchmark DSE results for surface code $d=11$ and 15. This figure captures nearly 25,000 unique simulation configurations in total, showcasing our simulator's capability to enable rapid and expansive system prototyping. Each simulation's runtime is normalized to an idealized \textit{lower bound} which includes only the critical path through the circuit's quantum operations, ignoring classical instruction costs. Furthermore, each DSE is split into two phases: a hardware phase, where only the classical hardware parameters in Tab. \ref{tab:default} are tuned, and a co-design phase, where compiler flags can also be modified.

The high-level trends are clear: larger code distances incur larger runtime overheads, and unsurprisingly, these overheads decrease as \texttt{VLEN}, the size of the vector registers, increases. We also see that runtime improvements saturate past a certain \texttt{VLEN}. At $d=11$ (15), the typical circuit layer has $\sim$120 ($\sim$220) parallelizable gates. These completely fit within the maximum execution lanes available at $\texttt{VLEN}=512$ (1024). Beyond this, the circuits don't benefit from more SIMD hardware resources. At lower \texttt{VLEN} vertical strips appear indicating simulations of the same hardware with different readout coalesce times (Sec. \ref{sec:qc-controller}); one such region is circled in Fig. \ref{fig:xqv-dse}.

It is evident that the hardware DSE phase typically saturates early and provides limited performance improvements. When analyzing instruction traces at the hardware DSE endpoints, we found chains of \texttt{vqm} and XOR/syndrome store instruction dependencies at the end of each SM round. After the \texttt{vqm} commits, the CPU stalls the \texttt{XOR} for $\sim$700 cycles until the dependent measurement results return from the controller, causing almost all \texttt{vqm}s to execute sequentially.

To avoid this, the compiler must reschedule all syndrome \texttt{XOR}s and stores after the round's last \texttt{vqm}. This requires two compiler additions. First, Xqv instructions are marked with side-effects (Sec. \ref{sec:compiler-backend}) that prohibit the compiler from moving \texttt{XOR}s around \texttt{vqm}s, so we added a flag to relax memory ordering between non-dependent quantum and classical instructions. Second, we provide \texttt{vqm}'s latency information to LLVM's scheduler which encourages it to push the dependent syndrome instructions further away so that executable instructions can mask the \texttt{vqm}'s latency.

In the co-design DSE phase, where we enabled these flags, normalized runtime drops considerably across all benchmarks, particularly at lower \texttt{VLEN}. In total, the DSEs reduce runtime per \texttt{VLEN} at $d=15$ by 1.55-5.47$\times$, reaching designs within 1.23-3.65$\times$ of their lower bounds. This is a clear example of how \textsb{our cycle-level simulator can reveal otherwise hidden cross-layer optimization opportunities} and how building off existing infrastructure makes those optimizations easier to implement.

\begin{figure}
    \centering
    \includegraphics[width=\columnwidth]{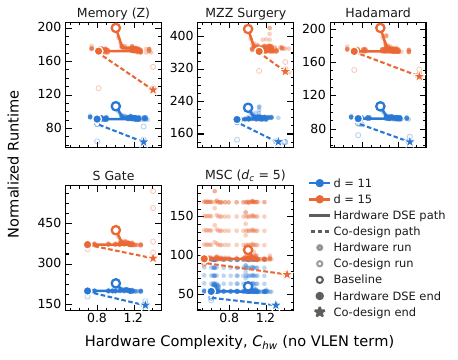}
    \vspace{-0.25cm}
    \caption{Hardware and co-design surface code DSEs for Xqs at (blue) $d=11$ and (orange) $d=15$. Each benchmark's runtime is normalized to its circuit lower bound, and VLEN cost is omitted from hardware complexity.}
    \label{fig:xqs-dse}
    \Description{}
    \vspace{-0.25cm}
\end{figure}

\subsubsection{Xqs}
Fig. \ref{fig:xqs-dse} shows per-benchmark DSEs for Xqs at $d=11$ and 15, comprising nearly 4,000 unique simulation configurations. Overall, both hardware and compiler modifications are much less effective at reducing runtimes, with the speedup between the initial and final configurations capped between just 1.55-1.67$\times$ (1.32-1.59$\times$) for $d=11$ (15). In fact, most DSE steps are restricted to only reducing hardware complexity. At $d=15$, the best design for each benchmark runs 75.6-321.6$\times$ slower than its lower bound, far exceeding the budgets imposed by QEC's tight quantum-classical feedback loops.

Instruction rescheduling does help in the co-design phase, but Xqs's poor performance is a fundamental limitation of its scalar instruction encodings. \textsb{While Xqv can amortize dependency stalls between classical and quantum instructions by batching operations together, Xqs suffers each stall independently and execution is effectively serialized}. This is especially detrimental for long-latency readout. Whereas Xqv averages an overlapping of $\sim$4-8 measurements on one readout line, Xqs only overlaps $\sim$1.1-1.4.

\subsection{Joint DSE}
\begin{figure}
    \centering
    \includegraphics[width=\columnwidth]{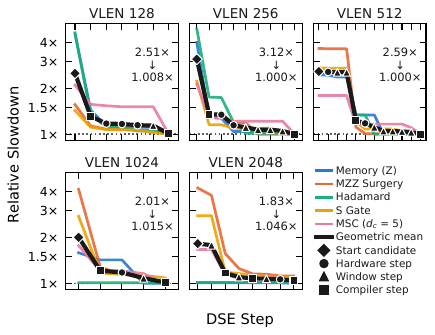}
    \vspace{-0.25cm}
    \caption{Joint Xqv DSE over all surface code benchmarks at $d=15$ showing slowdown relative to each benchmark's tailored best design. "Window steps" only adjust the readout coalesce time.}
    \label{fig:joint-dse}
    \vspace{-0.25cm}
    \Description{}
\end{figure}

We conduct a second DSE with $>$1,500 additional unique simulation configurations that, at each \texttt{VLEN}, jointly optimizes runtime across all $d=15$ surface code benchmarks, simultaneously. In Fig. \ref{fig:joint-dse}, we measure the slowdown of each benchmark relative to its fine-tuned design from Sec. \ref{sec:per-bench-xqv}. 

We select from a pool six candidate shared designs: each benchmark's tuned hardware, and a design taking the maximum value of every hardware parameter across them. Among these, the candidate with the lowest geomean slowdown across all benchmarks is chosen to start the DSE. Through iterative changes to the hardware and compiler settings as well as fine-tuning of readout coalesce windows, the DSE for each VLEN converges to a configuration that performs well across all benchmarks, achieving a geomean slowdown $\leq4.6$\%. This is yet another example demonstrating the value of the low-cost compiler-hardware co-design our toolchain provides.

\subsection{Overall Speedup}
\begin{figure}
    \centering
    \includegraphics[width=\columnwidth]{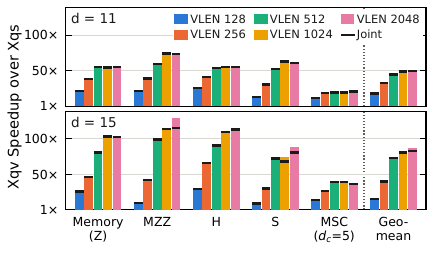}
    \vspace{-0.25cm}
    \caption{Per-benchmark and geomean speedups of Xqv runtimes vs. Xqs. Both use their best compiler-architecture co-designs. Black lines correspond to the joint co-design over all benchmarks.}
    \label{fig:xqv-speedup}
    \vspace{-0.25cm}
\end{figure}

We show the overall speedup between the best Xqv and Xqs designs in Fig. \ref{fig:xqv-speedup}. At $d=11$, Xqv achieves a maximum speedup of 74$\times$ for the lattice surgery MZZ circuit and a geomean speedup of 49$\times$ across all circuits. These numbers rise to 128$\times$ and 82$\times$, respectively at $d=15$. Clearly then, the benefits of vectorized instruction encoding are significant and two-fold: they encode FTQC programs much more efficiently while executing them much faster.

\section{Discussion \& Future Work}
Building on well-established, open-source tooling also promotes extensibility of and further research into our end-to-end toolchain.

The compiler can easily be extended to compile streams of logical operations, where our offline, compiled primitives can dynamically stitch together online and in real-time by propagating syndrome information across primitives \cite{Microsoft_QDK_EC, mccaskey2026cuda, wu2024lego}.

The architectural simulator can use gem5's multi-CPU simulation capabilities alongside our flexible controller model to simulate distributed, hierarchical control systems like RISC-Q \cite{liu2026scalable}, mapping multiple \texttt{QuantumController} instances to their own memory addresses. Since Q-CAST builds on the RISC-V ecosystem, we can also extend simulations with compatible RTL-level designs \cite{liu2026scalable,guo2026vectorizing} to capture hardware cost beyond the model used in this work.

Furthermore, by extending Q-CAST with a decoder endpoint for shared syndrome writes from the CPU, it can be used to model closed-loop QEC performance. An additional orchestrator module \cite{khalid2025impacts} could consume decoder results to perform Pauli updates and conditionally transmit the next logical primitive to our CPU model to be executed.
\section{Conclusion}
In this work, we introduced Q-CAST, an end-to-end toolchain built on existing classical compilation and simulation infrastructure that is capable of simulating FTQC programs with interleaved quantum and classical instruction streams. We target a vector ISA, Xqv, with multiple optimization passes that significantly reduce physical instruction overhead and compilation time and accelerate program execution. Our gem5-extended simulator, to the best of our knowledge, is the first to provide cycle-level execution traces of FTQC programs that enable rich, complex design space explorations which themselves reveal additional optimization opportunities. Taken together, Q-CAST can provide substantial value to system architects in the pursuit of scalable, performant FTQC systems.

\begin{acks}
This work was supported by Sygaldry Technologies, Inc. This material is also based upon work supported by the U.S. Department of Energy, Office of Science, Office of Advanced Scientific Computing Research, Accelerated Research in Quantum Computing under Award Number DE-SC0025633 and the U.S. National Science Foundation under Cooperative Agreement No. 2547483 through a subaward to the University of Michigan. This research used resources of the National Energy Research Scientific Computing Center, a DOE Office of Science User Facility supported by the Office of Science of the U.S. Department of Energy under Contract No. DE-AC02-05CH11231 using NERSC award NERSC DDR-ERCAP0035341. The authors also acknowledge NVIDIA Corporation for computational resources used in this work. The authors acknowledge AI assistance for implementing code changes within complex repositories and conducting large-scale experiments. All design ideas and manuscript text are the product and responsibility of the authors, and all results have been verified for accuracy. 
\end{acks}

\bibliographystyle{ACM-Reference-Format}
\bibliography{refs}

\end{document}